\documentclass[11pt]{article}
\usepackage[journal=jcap,stage=submission,logging=stdout]{jsty3-author}
\renewcommand{\linenumbers}{}
\newcommand{\planck}{\textit{Planck}\xspace}

\title{Constraints on inflationary gravitational waves and their contribution to the NANOGrav signal}

\author{a}{Alexandra Nemtinova}{anemtinova@student.unimelb.edu.au}{0009-0006-4821-0017}
\author{b}{Santiago Ag\"u\'i Salcedo}{saguisalcedo@uchicago.edu}{0009-0003-5390-6367}
\author{a}{Christian L. Reichardt}{christian.reichardt@unimelb.edu.au}{0000-0003-2226-9169}
\author{b,c,d}{Jessica A. Zebrowski}{j.z@uchicago.edu}{0000-0003-2375-0229}

\affiliation{a}{School of Physics, University of Melbourne, Parkville, VIC 3010, Australia}
\affiliation{b}{Kavli Institute for Cosmological Physics, University of Chicago, Chicago, IL 60637, USA}
\affiliation{c}{Department of Astronomy and Astrophysics, University of Chicago, Chicago, IL 60637, USA}
\affiliation{d}{Enrico Fermi Institute, University of Chicago, Chicago, IL 60637, USA}

\abstract{We present updated constraints on inflationary gravitational waves (IGWs), parameterized by the tensor-to-scalar ratio $r$ and the tensor spectral tilt $n_{\rm t}$, using the latest cosmic microwave background (CMB) data from \planck, ACT, BICEP/Keck, and SPT. We find 95\% confidence limits of $-1.1 < n_{\rm t} < 1.5$ and $r < 0.033$, providing the tightest CMB-only constraint on $n_{\rm t}$ to date. The upper limit on the tensor spectral tilt tightens significantly when data from LIGO-Virgo-KAGRA (LVK) are added, yielding $-1.24 < n_{\rm t} < 0.39$, an improvement over previous CMB+LVK constraints. We find that the Big Bang nucleosynthesis bound on the total IGW energy density gives a comparable upper limit, as tight as $n_{\rm t} < 0.40$. We also test whether the gravitational-wave background observed by pulsar timing arrays can be explained by a power-law primordial tensor spectrum. Combining the CMB, LVK, and NANOGrav data, we find that IGWs contribute less than 0.021\% of the NANOGrav signal at 95\% confidence. We discuss our constraints in light of different inflationary models.}

\begin{document}

\section{Introduction}

Inflationary gravitational waves (IGWs), also referred to as primordial tensor perturbations, are expected to be generated from quantum fluctuations of the gravitational field \cite{Grishchuk_1975, Starobinsky_1979, Rubakov_1982} during cosmic inflation, a period of nearly exponential expansion in the early Universe \cite{Starobinsky_1980, Guth_1981, Linde_1982}. As the Universe expands, IGW modes are stretched outside the causal horizon and subsequently re-enter the horizon \cite{Turner_1993, Watanabe_2006}, leaving a relic gravitational-wave (GW) background whose amplitude and frequency dependence retain information about the conditions during the earliest stages of cosmic evolution \cite{Maggiore_2000, Boyle_2008, Caprini_2018}. Current cosmic microwave background (CMB) observations place only upper limits on IGWs \cite{Planck_2020_inflation, BK_2021}, but combining constraints across different frequency bands offers a powerful probe of the physics of the early Universe \cite{Smith_2006, Lasky_2016, Campeti_2021}.

In this work, we constrain the shape of the primordial tensor power spectrum, assuming a power law parameterized by the tensor-to-scalar ratio $r$ and the tensor spectral tilt $n_{\rm t}$,
\begin{equation}
\label{eq:tensor_spectrum}
P_{\rm t}(f) = rA_{\rm s}\left(\frac{f}{f_*}\right)^{n_{\rm t}},
\end{equation}
where $A_{\rm s}$ is the primordial scalar amplitude and $f_* \simeq 1.55 \times 10^{-17}\,$Hz is the pivot frequency, corresponding to the wavenumber $k_{\rm t} = 0.01\,{\rm Mpc}^{-1}$.\footnote{This pivot is chosen to reduce the correlation between $r$ and $n_{\rm t}$ in the CMB data.} In the simplest single-field slow-roll inflationary models, $r$ and $n_{\rm t}$ satisfy the consistency relation $r = -8n_{\rm t}$ \cite{Liddle_1992}. Broader sets of inflationary models, such as multi-field inflation \cite[e.g.,][]{Price_2015} or effective field theories of inflation \cite[e.g.,][]{Cheung_2008}, replace this relation with the inequality $r < -8n_{\rm t}$. Allowing $n_{\rm t}$ to vary independently provides a data-driven test of inflation beyond the minimal slow-roll scenario \cite[e.g.,][]{Baumann_2016, Kamionkowski_2016, Guzzetti_2016}.

Since the tensor spectral tilt $n_{\rm t}$ determines how the primordial tensor power changes with frequency, $n_{\rm t}$ is best constrained by data spanning a broad frequency range. At the lowest frequencies, the primordial tensor power is constrained by CMB observations ($f \sim 10^{-19}$--$10^{-15}\,$Hz). At higher frequencies, pulsar timing arrays (PTAs) are sensitive to $f \sim 10^{-9}$--$10^{-7}\,$Hz and ground-based interferometers to $f \sim 10$--$10^3\,$Hz \cite{Maggiore_2000}. PTAs and interferometers extend the frequency lever arm for constraining $n_{\rm t}$ far beyond the CMB, and previous analyses have therefore combined PTA and interferometer data with CMB measurements \cite{Meerburg_2015, Cabass_2016, Lasky_2016, Paoletti_2022, Galloni_2023}. More recently, the North American Nanohertz Observatory for Gravitational Waves (NANOGrav) and other PTA collaborations have reported evidence, at a significance of up to $\sim 4\sigma$, for a stochastic GW background at nanohertz frequencies \cite{Agazie_2023, Reardon_2023, Xu_2023, Antoniadis_2023}, while the Laser Interferometer Gravitational-Wave Observatory (LIGO), Virgo, and KAGRA (LVK) collaborations have placed an updated upper limit on a stochastic GW background \cite{LVK_2026}. Big Bang nucleosynthesis (BBN) provides an additional integral bound on the total GW energy density over a wide frequency range, from $f \sim 10^{-12}\,$Hz \cite{Caprini_2018} up to $10^4$--$10^8\,$Hz \cite{Agazie_2025, Calcagni_2021, Vagnozzi_2023}.

A recent analysis \cite{Galloni_2023} combines data from \planck, the Background Imaging of Cosmic Extragalactic Polarization (BICEP) and Keck Array experiments (hereafter BICEP/Keck), LVK, and NANOGrav to constrain $r$ and $n_{\rm t}$. The combination of \planck, BICEP/Keck, and LVK data yields $-1.37 < n_{\rm t} < 0.42$ and $r < 0.028$ at the 95\% confidence level (CL), with $r$ defined at $k_{\rm t} = 0.01\,{\rm Mpc}^{-1}$. Replacing LVK with the NANOGrav 12.5-year data \cite{Arzoumanian_2020} gives $0.47 < n_{\rm t} < 0.85$ and $r < 0.033$, suggesting that a single power-law primordial tensor spectrum cannot simultaneously account for the NANOGrav signal and the LVK upper limit. This conclusion, however, rests on the assumption that the entire NANOGrav signal is of inflationary origin.

Here, we go further and ask how much of the NANOGrav signal can be attributed to IGWs. The stochastic GW background observed by PTAs is widely expected to be dominated by supermassive black hole binaries \cite{Agazie_2023_SMBHB, Antoniadis_2024}, although a cosmological contribution cannot yet be excluded \cite{Afzal_2023}. We also extend the analysis of ref.~\cite{Galloni_2023} by including recent CMB measurements from the Atacama Cosmology Telescope (ACT) and the South Pole Telescope (SPT), the latest NANOGrav and LVK results, and a BBN integral bound. In addition, we qualitatively compare our results with the predictions of inflationary models that satisfy or violate the consistency relation, as well as models that predict departures from a power law.

This work is organized as follows. In section~\ref{sec:theory}, we relate the primordial tensor power spectrum to the present-day IGW spectral energy density and motivate the power-law assumption. The CMB and GW datasets used in our analysis, as well as the BBN bound, are described in section~\ref{sec:datasets}, and the statistical methods used to derive parameter constraints are outlined in section~\ref{sec:methodology}. We present the resulting constraints on $r$ and $n_{\rm t}$ in section~\ref{sec:results} and compare them with inflationary models. Finally, our main results are summarized in section~\ref{sec:conclusions}.

\section{Theoretical framework}
\label{sec:theory}

In our analysis, we constrain the tensor-to-scalar ratio $r$ and the tensor spectral tilt $n_{\rm t}$ with observations of GWs at different epochs. The CMB probes the primordial tensor power spectrum through the GWs present at recombination, whereas NANOGrav and LVK measure the present-day GW spectral energy density, and light-element abundances bound the total GW energy density at the time of BBN. Combining these observations therefore requires relating the primordial tensor power spectrum to the observed quantity at each of these three epochs. For the CMB, we rely on the Boltzmann code \texttt{CLASS} \cite{Blas_2011_ascl, Blas_2011} to propagate the primordial tensor power spectrum to the CMB observables. Here, we describe how we relate the primordial tensor power spectrum to the present-day IGW spectral energy density, and then to the total IGW energy density during BBN.

\paragraph{Present-day IGW spectral energy density.}

Each IGW mode remains frozen until it re-enters the horizon, after which the mode evolves with the cosmic expansion. This evolution depends on two effects: (1) the number of relativistic degrees of freedom when the mode re-enters the horizon, and (2) whether the mode re-enters during radiation or matter domination. The present-day IGW spectral energy density can then be expressed in terms of the primordial tensor power spectrum as \cite{Caprini_2018}
\begin{equation}
\label{eq:h2_omega_igw}
h^2\Omega_{\rm IGW}(f) = \frac{h^2\Omega_{\rm rad}^0}{24}{\cal G}(f)P_{\rm t}(f){\cal T}(f).
\end{equation}
Here, $h$ is the dimensionless Hubble constant, and $h^2\Omega_{\rm rad}^0 \simeq 4.2 \times 10^{-5}$ denotes the present-day radiation energy density (assuming three relativistic neutrino species). The factor ${\cal G}(f)$ accounts for the first effect and, at the frequencies relevant to our analysis, takes the values \cite{Figueroa_2019}
\begin{equation}
\label{eq:gf}
{\cal G}(f) \simeq
\begin{cases}
1, & f = f_{\rm CMB}\\
0.83, & f = f_{\rm NANO}\\
0.39, & f = f_{\rm LVK}
\end{cases},
\end{equation}
where $f_{\rm CMB}$ denotes the frequencies probed by the CMB, and $f_{\rm NANO}$ and $f_{\rm LVK}$ are the NANOGrav and LVK reference frequencies defined in section~\ref{sec:datasets}. The final term, ${\cal T}(f)$, is the transfer function that accounts for the second effect,
\begin{equation}
{\cal T}(f) = 1+\frac{9}{16}\left(\frac{f_{\rm eq}}{\sqrt{2}f}\right)^2,
\end{equation}
where $f_{\rm eq} \simeq 2.1 \times 10^{-17}\,$Hz is the present-day frequency of the IGW mode that re-entered the horizon at matter--radiation equality.

\paragraph{Total IGW energy density during BBN.}

IGWs also contribute to the total relativistic energy density during BBN. An increase in the relativistic energy density during BBN is typically reported in terms of a change, $\Delta N_{\rm eff}$, to the effective number of relativistic species. We use the expression from ref.~\cite{Maggiore_2000}, which relates this change to the present-day IGW spectral energy density $h^2\Omega_{\rm IGW}(f)$,
\begin{equation}
\label{eq:bbn}
\Delta N_{\rm eff} \equiv N_{\rm eff}-3 = \frac{1}{5.6 \times 10^{-6}}\int_{f_{\rm BBN}}^{f_{\rm end}}\frac{df}{f}h^2\Omega_{\rm IGW}(f).
\end{equation}
The integral starts at $f_{\rm BBN} \sim 10^{-12}\,$Hz, the present-day frequency of the IGW mode that re-entered the horizon at the onset of BBN ($T \sim 0.1\,$MeV) \cite{Caprini_2018}. The upper cutoff of the integral, $f_{\rm end}$, is the present-day frequency corresponding to the horizon size at the end of inflation. We consider two cases, $f_{\rm end} = 10^4\,$Hz \cite{Agazie_2025} and $10^8\,$Hz \cite{Calcagni_2021, Vagnozzi_2023}, corresponding to inflation ending at $T \sim 10^{12}\,$GeV and at the grand unification scale, $T \sim 10^{16}\,$GeV, respectively \cite{Caprini_2018}. We neglect any effect of reheating on the spectral shape of the IGWs. For the values of $r$ allowed by the CMB, the BBN bound becomes important only for positive tensor spectral tilts ($n_{\rm t} > 0$). For this reason, we set ${\cal G}(f) = 0.39$, which is accurate at the high frequencies that dominate the integral when $n_{\rm t} > 0$.

\subsection{Inflationary models and the power-law assumption}

We now consider the theoretical justification for assuming a power-law primordial tensor spectrum, eq.~\eqref{eq:tensor_spectrum}. This assumption is well justified over the narrow range of angular scales probed by CMB surveys. However, extending the power-law behavior across at least 23 decades in frequency requires meeting two conditions. First, the IGW modes across the entire frequency range must exit the horizon during a single phase of slow-roll inflation. Second, these modes must originate from quantum fluctuations of the gravitational field.

Both of these conditions are realized in single-field inflationary models, where the expansion is driven by a single scalar field, the inflaton, rolling down its potential. The tensor-to-scalar ratio $r$ and the tensor spectral tilt $n_{\rm t}$ depend on the same derivatives of the inflaton potential, leading to the consistency relation $r = -8n_{\rm t}$ of the simplest single-field slow-roll models, where $r = 16\epsilon$ and $n_{\rm t} = -2\epsilon$, with $\epsilon$ the first slow-roll parameter. Any deviations from this consistency relation or from power-law behavior would be evidence for more complex inflationary models.

\paragraph{Beyond the consistency relation.}

Several classes of inflationary models break the consistency relation while preserving the power-law prediction, for instance by introducing mechanisms that amplify the scalar perturbations. The power-law behavior for IGWs is retained as long as both conditions above continue to hold. One such possibility is described by the effective field theory of inflation \cite{Cheung_2008}, in which the inflaton perturbations propagate at a speed $c_{\rm s}$ less than the speed of light ($c_{\rm s} < 1$). In these models, the amplitude of the scalar perturbations is enhanced by a factor of $c_{\rm s}^{-1}$, while the tensor amplitude is unchanged. This lowers the tensor-to-scalar ratio, $r \propto c_{\rm s}$, but leaves the tensor spectral tilt unchanged, since it depends only on the expansion history. This leads to a violation of the consistency relation of the form
\begin{equation}
\label{eq:violation_rnt}
r < -8n_{\rm t}.
\end{equation}
Another example is the presence of additional light fields during inflation, with masses $m \ll H$, where $H$ is the Hubble rate during inflation. The additional fields again amplify the scalar perturbations, which leads to a violation of the same form as eq.~\eqref{eq:violation_rnt} \cite{Price_2015}.

\paragraph{Beyond the power law.}

The models above violate the consistency relation but keep a power-law shape. Dissipative inflation models, in which the inflaton interacts with an environment of additional degrees of freedom, may instead deviate from the power-law prediction. The dissipative inflation paradigm has received increased attention in recent years \cite{LopezNacir_2012, AguiSalcedo_2024}, with a growing emphasis on the role of gravity in these models \cite{AguiSalcedo_2026, Christodoulidis_2026, Christodoulidis_2026_gravity}. Warm inflation, in which the environment is a thermal bath, is a special case of such dissipative models \cite{Berera_1995, Bartrum_2014, Berghaus_2020, Berghaus_2025}. In addition to the standard production from quantum fluctuations of the gravitational field, IGWs can be sourced by the anisotropic stress of the environment, a mechanism studied in refs.~\cite{Qiu_2021, Klose_2022, Montefalcone_2025}. Axion inflation is a well-studied example in which this sourced contribution can dominate, with a gauge field playing the role of the environment. In this model, the inflaton is a pseudo-scalar field $\phi$ coupled to a U(1) gauge field through an axion-like coupling $\phi F_{\mu\nu}\tilde{F}^{\mu\nu}$, where $F_{\mu\nu}$ is the gauge field strength tensor and $\tilde{F}^{\mu\nu}$ is its dual. As the inflaton rolls down its potential, it generates an instability of the gauge field, which then sources IGWs \cite{Cook_2012}. This production is very sensitive to how the instability evolves, and as the instability grows, the sourced IGWs depart from a power law with a fixed tensor spectral tilt. This model can produce peaks in the primordial tensor power spectrum at frequencies probed by PTAs and interferometers \cite{Garcia-Bellido_2024, Barbon_2026}. The robustness of these peaks to spatial inhomogeneities of the inflaton is still under study \cite{Figueroa_2023, Figueroa_2025}.

In summary, many, but not all, inflationary models are expected to produce a power-law primordial tensor spectrum. The model inferences presented in section~\ref{sec:results} necessarily apply only to inflationary models that predict such a spectrum over the frequencies constrained by the data, and not to axion inflation or other dissipative models that break the power law. We also remind the reader that current CMB and GW observations constrain the primordial tensor power spectrum in three widely spaced frequency bands. With these three constraints, a two-parameter power-law model is a natural form to consider with the current data.

\section{Datasets}
\label{sec:datasets}

Taken together, the CMB, NANOGrav, LVK, and BBN data probe the primordial tensor power spectrum across at least 23 decades of frequency, from $f \sim 10^{-19}$ to $10^4$--$10^8\,$Hz. Here, we describe the data used from each probe for the $r$ and $n_{\rm t}$ constraints in this work.

\subsection{CMB datasets}

We use CMB temperature and polarization power spectrum measurements from the \planck, ACT, BICEP/Keck, SPT-3G, and SPTpol experiments. Each dataset provides the best current measurement of at least one of the temperature ($T$) and $E$- and $B$-mode polarization power spectra ($TT$, $TE$, $EE$, $BB$) over some range of angular scales. Hereafter, we refer to the combination of these measurements as ``CMB.'' Together, the CMB measurements anchor the observational limits on the primordial tensor power spectrum at the lowest frequencies ($f \sim 10^{-19}$--$10^{-15}\,$Hz).

\paragraph{\planck.}

The \planck satellite has measured CMB temperature and polarization anisotropies over the full sky \cite{Planck_2020_overview}. We use the \planck Public Release 3 (PR3) $T \& E$ high-$\ell$ lite likelihood as well as the low-$\ell$ temperature likelihood \cite{Planck_2020}. To avoid double-counting modes shared with the ground-based experiments, we follow ref.~\cite{Louis_2025} and restrict the \planck data to $\ell < 1000$ in $TT$ and $\ell < 600$ in $TE/EE$. Both \planck likelihoods depend on an overall calibration parameter, which we take to be common with ACT, as described below. Instead of the \planck low-$\ell$ $EE$ likelihood, we use a Gaussian prior on the optical depth to reionization, $\tau_{\rm reio} = 0.0566 \pm 0.0058$ \cite{Pagano_2020}.

\paragraph{ACT.}

The ACT experiment has surveyed approximately $19{,}000\,{\rm deg}^2$ of the sky \cite{Naess_2025}, with roughly $10{,}000\,{\rm deg}^2$ used for the Data Release 6 (DR6) power spectra \cite{Louis_2025}. We use the ACT DR6 likelihood for the $TT$, $TE$, and $EE$ power spectra over $600 \leq \ell \leq 6500$. The likelihood includes two nuisance parameters, an overall calibration and a polarization efficiency. Because the ACT maps are calibrated against \planck \cite{Louis_2025}, we use a single calibration parameter common to the \planck and ACT likelihoods.

\paragraph{BICEP/Keck.}

The BICEP/Keck experiments are conducting a deep CMB polarization survey of the southern sky. We use the BICEP/Keck 2018 (BK18) $BB$ power spectrum measurement \cite{BK_2021}, which is based on an effective area of $400$--$600\,{\rm deg}^2$, depending on the observing frequency. The BK18 likelihood combines $BB$ auto- and cross-spectrum measurements from BICEP2, the Keck Array, BICEP3, \planck, and the Wilkinson Microwave Anisotropy Probe (WMAP), with the wide frequency coverage used to separate the CMB signal from Galactic dust and synchrotron emission, and includes seven nuisance parameters. The BK18 data provide the most sensitive measurement of the CMB $BB$ power spectrum at $20 < \ell < 330$.

\paragraph{SPT-3G.}

The SPT-3G receiver on the South Pole Telescope is conducting a survey of approximately $10{,}000\,{\rm deg}^2$ of the southern sky \cite{Vitrier_2026}. We use the SPT-3G D1 $T \& E$ \cite{Camphuis_2026, Quan_2026} and $BB$ \cite{Zebrowski_2025} lite likelihoods, based on observations of the $1500\,{\rm deg}^2$ SPT-3G Main field collected during the 2019--2020 observing seasons. The temperature and polarization data cover $400 \leq \ell \leq 3000$ in $TT$ and $400 \leq \ell \leq 4000$ in $TE$ and $EE$. The $T \& E$ lite likelihood includes two nuisance parameters for the temperature and polarization calibrations. The $BB$ band powers cover $32 \leq \ell < 502$ and provide one of the most sensitive measurements of the CMB $BB$ power spectrum at intermediate angular scales ($330 \lesssim \ell \lesssim 500$).

\paragraph{SPTpol.}

We use the public SPTpol $BB$ lite likelihood \cite{Sayre_2020}, which is based on data from the full $500\,{\rm deg}^2$ SPTpol survey. The resulting $BB$ band powers cover $52 < \ell < 2301$ and provide the best measurement of the CMB $BB$ power spectrum at small angular scales ($\ell \gtrsim 500$).

We take the CMB likelihoods to be independent despite some overlap in the sky coverage and angular multipole ranges. ACT, located in Chile, shares little sky with the South Pole experiments, so correlations between them can be neglected. The three $BB$ measurements do come from overlapping surveys, but wherever two of them overlap, one of the two measurements has significant noise: SPT-3G and SPTpol at $\ell \lesssim 330$, where they overlap with BK18; and SPTpol at $330 \lesssim \ell \lesssim 500$, where it overlaps with SPT-3G. Treating the CMB likelihoods as independent is therefore a reasonable approximation.

\subsection{NANOGrav}

Moving up in frequency, the next constraints on the primordial tensor power spectrum come from observations of pulsar timing delays \cite{Sazhin_1978}. PTAs constrain the GW spectral energy density at frequencies $f \sim 10^{-9}$--$10^{-7}\,$Hz. Of the several PTAs reporting evidence for a stochastic GW background \cite{Agazie_2023, Reardon_2023, Xu_2023, Antoniadis_2023}, we use the NANOGrav 15-year measurement \cite{Agazie_2023}. Specifically, we adopt the constraints on $\mu_{\rm NANO} \equiv \log_{10}\left(h^2\Omega_{\rm GW}(f_{\rm NANO})\right)$, the logarithm of the GW spectral energy density at the NANOGrav reference frequency $f_{\rm NANO} \simeq 2.0 \times 10^{-9}\,$Hz, for the constant power-law model reported in ref.~\cite{Agazie_2026}. The likelihood term is
\begin{equation}
\label{eq:nanograv}
-2\ln{\cal L}_{\rm NANO} = \frac{\left[\log_{10}\left(h^2\Omega_{\rm IGW}(f_{\rm NANO})\right)-\mu_{\rm NANO}\right]^2}{\sigma_{\rm NANO}^2},
\end{equation}
where $\mu_{\rm NANO} = -9.70$ and the uncertainty is $\sigma_{\rm NANO} = 0.22$. As we discuss in section~\ref{subsec:nanograv_fraction}, the observed stochastic GW background is expected to include contributions from supermassive black hole binaries \cite{Agazie_2023_SMBHB, Antoniadis_2024} in addition to any IGWs.

We expect that reducing the NANOGrav measurement to a single reference frequency is a reasonable approximation for constraining the primordial tensor power spectrum. The NANOGrav band spans roughly one decade in frequency, whereas $f_{\rm NANO}$ lies about eight decades above the pivot frequency $f_*$, so the tensor spectral tilt inferred from the CMB and NANOGrav data should be set mainly by the frequency separation between the two probes rather than by the spectral slope within the NANOGrav band, which we neglect.

\subsection{LIGO-Virgo-KAGRA}

Data collected from the LVK ground-based laser interferometers have been used to search for a stochastic GW background at frequencies $f \sim 10$--$10^3\,$Hz \cite{LVK_2021, LVK_2026}. As in the PTA frequency band, the stochastic GW background at LVK frequencies is expected to have significant contributions from astrophysical sources such as compact binary mergers \cite{LV_2018}. We neglect astrophysical contributions, noting that this assumption is conservative for an upper limit. From the combined data of the first three observing runs and the first part of the fourth observing run, the LVK collaborations \cite{LVK_2026} report a 95\% CL upper limit of $h^2\Omega_{\rm GW}(f_{\rm LVK}) < 1.34 \times 10^{-9}$ at $f_{\rm LVK} = 25\,$Hz, marginalized over the spectral index of a power-law spectrum with a log-uniform prior on the amplitude, converted from $\Omega_{\rm GW}$ assuming $h = 0.679$. We approximate this 95\% CL limit by a Gaussian likelihood on the GW spectral energy density, centered at zero with an uncertainty of $\sigma_{\rm LVK} = 6.7 \times 10^{-10}$ (half the 95\% CL limit),
\begin{equation}
-2\ln{\cal L}_{\rm LVK} = \frac{\left(h^2\Omega_{\rm IGW}(f_{\rm LVK})\right)^2}{\sigma_{\rm LVK}^2}.
\end{equation}

\subsection{Big Bang nucleosynthesis}
\label{subsec:bbn}

As described in section~\ref{sec:theory}, IGWs contribute to the relativistic energy density during BBN, which is commonly expressed through $N_{\rm eff}$. A larger energy density, and thus a larger $N_{\rm eff}$, increases the expansion rate of the Universe. This faster expansion causes the neutron--proton reactions to freeze out at a higher temperature, resulting in more neutrons and hence more $^4$He \cite{Olive_2000, Iocco_2009}. Observations of light-element abundances therefore limit $\Delta N_{\rm eff} \equiv N_{\rm eff}-3$, which we relate to the IGW spectral energy density through eq.~\eqref{eq:bbn}. In this work, we use the upper limit $\Delta N_{\rm eff} < 0.151$ at 95\% CL from ref.~\cite{Yeh_2026}.

\section{Methodology}
\label{sec:methodology}

We constrain the two parameters describing the primordial tensor power spectrum, $r$ and $n_{\rm t}$, as follows. We sample from the CMB posterior using a Markov chain Monte Carlo (MCMC) analysis. Where used, the LVK and NANOGrav likelihoods are added through importance sampling. The BBN bound is evaluated by computing the integral in eq.~\eqref{eq:bbn} numerically over a grid in the $r$--$n_{\rm t}$ plane.

\subsection{MCMC analysis}

We sample the CMB posterior with the MCMC sampler implemented in \texttt{Cobaya} (v3.6.2) \cite{Lewis_2002, Neal_2005, Lewis_2013, Torrado_2019_ascl, Torrado_2021}. The sampled parameter space includes the six $\Lambda$CDM parameters, two tensor parameters ($r$, $n_{\rm t}$), and 11 nuisance parameters (two for \planck and ACT combined, seven for BK18, and two for SPT-3G), giving a total of 19 parameters. The priors\footnote{We sample $r$ and $n_{\rm t}$ directly with uniform priors, as in ref.~\cite{Galloni_2023}, rather than sampling the tensor-to-scalar ratios at two scales as done in refs.~\cite{Planck_2020_inflation, Paoletti_2022}. The prior of the two-scale parameterization pulls $n_{\rm t}$ toward zero \cite{Paoletti_2022, Galloni_2023}.} adopted for the cosmological parameters are listed in table~\ref{tab:priors}. At each MCMC step, the predicted CMB power spectra are computed with the Boltzmann code \texttt{CLASS} (v3.3.4) \cite{Blas_2011_ascl, Blas_2011} and compared with the data through the likelihoods described in section~\ref{sec:datasets}. The chains are run until the Gelman--Rubin statistic \cite{Gelman_1992} satisfies $R-1 < 0.01$. We use \texttt{GetDist} (v1.7.7) \cite{Lewis_2019_ascl, Lewis_2025} to analyze and visualize the resulting posterior distributions.

\begin{table}[t]
    \centering
    \begin{tabular}{lc}
    \hline
    \textbf{Parameter} & \textbf{Prior}\\
    \hline
    $\Omega_{\rm b}h^2$ & ${\cal U}(0.017, 0.027)$\\
    $\Omega_{\rm c}h^2$ & ${\cal U}(0.09, 0.15)$\\
    $100\theta_{\rm s}$ & ${\cal U}(1.038, 1.044)$\\
    $\ln(10^{10}A_{\rm s})$ & ${\cal U}(2.6, 3.5)$\\
    $n_{\rm s}$ & ${\cal U}(0.9, 1.1)$\\
    $\tau_{\rm reio}$ & ${\cal N}(0.0566, 0.0058^2)$\\
    $r$ & ${\cal U}(0.0, 2.0)$\\
    $n_{\rm t}$ & ${\cal U}(-5.0, 5.0)$\\
    \hline
    \end{tabular}
    \caption{Priors on the cosmological parameters used in the MCMC analysis. Here, $\Omega_{\rm b}h^2$ and $\Omega_{\rm c}h^2$ are the baryon and cold dark matter densities, $\theta_{\rm s}$ is the angular size of the sound horizon at decoupling, $A_{\rm s}$ and $n_{\rm s}$ are the amplitude and spectral tilt of the primordial scalar power spectrum, $\tau_{\rm reio}$ is the optical depth to reionization, and $r$ and $n_{\rm t}$ are the tensor-to-scalar ratio and the tensor spectral tilt, respectively. ${\cal U}(a, b)$ denotes a uniform prior between $a$ and $b$, and ${\cal N}(\mu, \sigma^2)$ a Gaussian prior with mean $\mu$ and variance $\sigma^2$.}
    \label{tab:priors}
\end{table}

Running a separate MCMC analysis for each combination of datasets would be computationally expensive, since every step requires a full Boltzmann calculation of the CMB power spectra. The LVK and NANOGrav likelihoods, in contrast, are inexpensive to evaluate, as they depend on the model parameters only through $h^2\Omega_{\rm IGW}(f)$ at a single frequency, eq.~\eqref{eq:h2_omega_igw}. We thus add the LVK and NANOGrav data using importance sampling \cite{Lewis_2002} when deriving the parameter constraints presented in section~\ref{sec:results}.

\section{Results}
\label{sec:results}

\begin{figure}[t]
    \centering
    \includegraphics{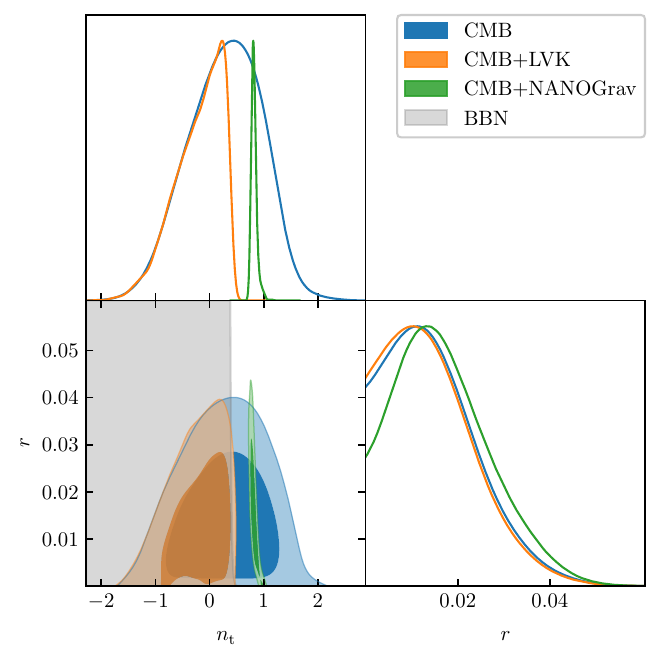}
    \caption{Marginalized 1D and 2D posterior probability distributions for $r$ and $n_{\rm t}$ from CMB alone (blue), CMB+LVK (orange), and CMB+NANOGrav (green). In the 2D panel, the inner and outer contours show the 68\% and 95\% CL regions, respectively. The gray region is allowed by the BBN bound, eq.~\eqref{eq:bbn}, with $\Delta N_{\rm eff} = N_{\rm eff}-3 < 0.151$ at 95\% CL and an upper cutoff of $f_{\rm end} = 10^8\,$Hz.}
    \label{fig:r_nt_corner_bbn}
\end{figure}

We now present the inferred constraints on the tensor-to-scalar ratio $r$ and the tensor spectral tilt $n_{\rm t}$ for four data combinations: CMB, CMB+LVK, CMB+NANOGrav, and BBN. Figure~\ref{fig:r_nt_corner_bbn} shows the marginalized posterior distributions of $r$ and $n_{\rm t}$ for the CMB, CMB+LVK, and CMB+NANOGrav data, together with the region allowed by the BBN bound. The 95\% CL intervals for $r$ and $n_{\rm t}$ from combinations of the CMB and other datasets are summarized in table~\ref{tab:constraints}. We discuss the results for each data combination in more detail below, focusing on the tensor spectral tilt. Finally, we test whether the CMB, NANOGrav, and LVK measurements can be explained by a power-law primordial tensor spectrum, finding that IGWs can contribute at most 0.021\% (95\% CL) of the NANOGrav signal.

\begin{figure}[t]
    \centering
    \includegraphics{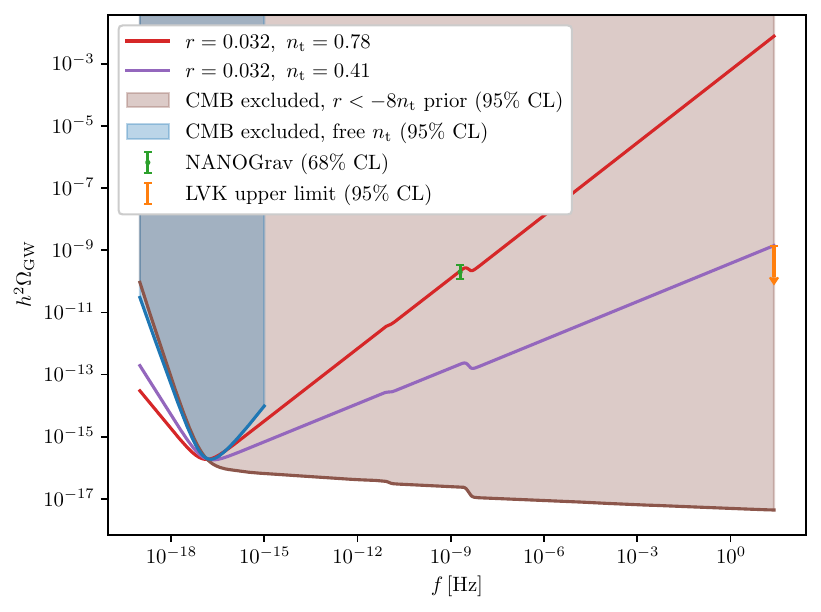}
    \caption{Present-day IGW spectral energy densities $h^2\Omega_{\rm IGW}(f)$ for $r = 0.032$ and $n_{\rm t} = 0.78$ (red) and $0.41$ (purple). The change in slope at $f_{\rm eq} \simeq 2.1 \times 10^{-17}\,$Hz reflects modes that re-entered the horizon during matter domination. The steps at higher frequencies arise from the increase in the number of relativistic degrees of freedom at higher temperatures, which reduces ${\cal G}(f)$ in eq.~\eqref{eq:gf}. The blue and brown shaded regions are excluded by the CMB data at 95\% CL without and with the prior $r < -8n_{\rm t}$ of eq.~\eqref{eq:violation_rnt}, respectively. The orange arrow shows the LVK upper limit at 95\% CL, and the green point shows the NANOGrav measurement with its 68\% CL uncertainty.}
    \label{fig:h2_omega_gw_constraints}
\end{figure}

Recall that the pivot frequency $f_*$, at which the primordial tensor power depends only on $r$, is chosen to be near the center of the frequency range probed by the CMB. As a result, the CMB observations constrain $r$ well, while the constraints on $n_{\rm t}$ are weak and approximately symmetric between positive and negative values. NANOGrav and LVK, in contrast, constrain $h^2\Omega_{\rm IGW}(f)$ at frequencies far from the pivot, and BBN bounds the integral of the IGW spectral energy density up to even higher frequencies. These high-frequency probes are very sensitive to positive tensor spectral tilts, for which the IGW spectral energy density grows with frequency, but not to negative ones, for which the IGW spectral energy density falls far below current sensitivities. These dependencies are illustrated in figure~\ref{fig:h2_omega_gw_constraints}, which shows $h^2\Omega_{\rm IGW}(f)$ for $r = 0.032$ and two values of the tensor spectral tilt, $n_{\rm t} = 0.78$ (red line) and $n_{\rm t} = 0.41$ (purple line). The figure also shows the regions excluded by the CMB data without (blue) and with (brown) the prior $r < -8n_{\rm t}$, as well as the NANOGrav measurement (green point) and the LVK upper limit (orange arrow).

\subsection{Primordial tensor power spectrum}

\paragraph{CMB-only.}

Using CMB data alone, we obtain
\begin{equation}
-1.1 < n_{\rm t} < 1.5, \quad r < 0.033 \quad (95\%\ {\rm CL}).
\end{equation}
The CMB posteriors are shown by the blue lines and contours in figure~\ref{fig:r_nt_corner_bbn}. Without a detection of $r$, the CMB constraints on $n_{\rm t}$ depend strongly on the prior volume. The uniform prior on $r$ used here favors values of $r$ comparable to the current upper limit. For such values, a highly negative tensor spectral tilt would produce excess CMB anisotropy power on large angular scales, whereas a highly positive tensor spectral tilt would produce excess power on small angular scales. Replacing the uniform prior with a log-uniform prior gives more weight to very small values of $r$, where the data are almost insensitive to $n_{\rm t}$, and therefore yields an $n_{\rm t}$ posterior nearly identical to the $n_{\rm t}$ prior.

The ACT and SPT data tighten the CMB-only upper limit on $n_{\rm t}$ by more than a factor of two, from $n_{\rm t} < 3.54$ in ref.~\cite{Galloni_2023} to $n_{\rm t} < 1.5$ (table~\ref{tab:constraints}), making this the tightest CMB-only constraint on $n_{\rm t}$ to date. Both experiments extend the multipole coverage to smaller angular scales, where a positive tensor spectral tilt would produce excess power. Ref.~\cite{Galloni_2023} does not include ACT or SPT data; it uses the full \planck PR3 high-$\ell$ and lensing likelihoods, the Public Release 4 (PR4) low-$\ell$ polarization likelihood \cite{Tristram_2022} (which includes the large-scale $BB$ spectrum), and the BK18 data. The lower limit on $n_{\rm t}$ is similar because both analyses include the large-scale temperature and BK18 data that are key to this limit. The 1D upper limit on $r$ in ref.~\cite{Galloni_2023} is slightly tighter, $r < 0.029$, because their upper limit on $n_{\rm t}$ is weaker. The CMB constraint on $r$ is weakest near $n_{\rm t} \simeq 0.4$ and tightens as $n_{\rm t}$ moves away from this value (figure~\ref{fig:r_nt_corner_bbn}), so a wider allowed range of $n_{\rm t}$ lowers the marginalized limit on $r$. For the same reason, our limit $r < 0.033$ is slightly tighter than the BK18 limit \cite{BK_2021}, which does not vary $n_{\rm t}$.

\begin{table}[t]
    \centering
    \begin{tabular}{lcc}
    \hline
    \textbf{Data} & $n_{\rm t}$ & $r$\\
    \hline
    CMB, free $n_{\rm t}$ & $[-1.1, 1.5]$ & $< 0.033$\\
    CMB, $r = -8n_{\rm t}$ & -- & $< 0.035$\\
    CMB, $r < -8n_{\rm t}$ & $[-1.3, 0.0]$ & $< 0.030$\\
    CMB+LVK & $[-1.24, 0.39]$ & $< 0.032$\\
    CMB+NANOGrav & $[0.74, 0.97]$ & $< 0.036$\\
    \hline
    \end{tabular}
    \caption{95\% CL constraints on $n_{\rm t}$ and $r$ from the CMB data alone, with the consistency relation or the prior $r < -8n_{\rm t}$ of eq.~\eqref{eq:violation_rnt}, and combined with the LVK and NANOGrav data.}
    \label{tab:constraints}
\end{table}

For the CMB data, we also consider what happens if we impose either the consistency relation ($r = -8n_{\rm t}$) or the prior $r < -8n_{\rm t}$ of eq.~\eqref{eq:violation_rnt}. When assuming the consistency relation, we find a 95\% CL upper limit of $r < 0.035$. This limit is consistent with the limit reported in ref.~\cite{BK_2021} for the BK18 data, as one would expect since the BK18 data provide nearly all the constraining power in this case. The limit on $r$ tightens when we relax the consistency relation to the prior $r < -8n_{\rm t}$, becoming $r < 0.030$ at 95\% CL. This tightening occurs because, as noted above, larger values of $r$ are disfavored as $n_{\rm t}$ becomes more negative. The corresponding 95\% CL interval for the tensor spectral tilt is $-1.3 < n_{\rm t} < 0.0$, where the upper limit is set by the prior. We do not derive $r$ and $n_{\rm t}$ constraints under these two priors for the CMB+LVK and CMB+NANOGrav data because (1) under these priors, IGWs cannot account for the stochastic GW background detected by NANOGrav (we quantify the allowed IGW fraction in section~\ref{subsec:nanograv_fraction}), and (2) these priors predict a negligible IGW spectral energy density in the LVK frequency band (brown region in figure~\ref{fig:h2_omega_gw_constraints}), so adding LVK would not add useful information.

\paragraph{CMB+LVK.}

Adding the upper limit on the GW spectral energy density at $f \sim 10$--$10^3\,$Hz from the LVK interferometers to the CMB data gives
\begin{equation}
-1.24 < n_{\rm t} < 0.39, \quad r < 0.032 \quad (95\%\ {\rm CL}).
\end{equation}
The CMB+LVK results are shown by the orange lines and contours in figure~\ref{fig:r_nt_corner_bbn}. The LVK data tighten the upper limit on $n_{\rm t}$ by more than a factor of three but leave the lower limit largely unchanged, with a small shift due to the renormalization of the posterior. Because LVK frequencies lie about 18 decades above the pivot frequency $f_*$ (see the position of the orange arrow in figure~\ref{fig:h2_omega_gw_constraints}), even tiny changes in the tensor spectral tilt dramatically shift the predicted IGW spectral energy density at $f_{\rm LVK}$. The purple line in figure~\ref{fig:h2_omega_gw_constraints} shows that a spectrum with $n_{\rm t} = 0.41$, just above our upper limit, reaches the LVK upper limit. More generally, increasing $n_{\rm t}$ by only 0.026, just 1\% of the width of the CMB-only 95\% CL interval, increases $h^2\Omega_{\rm IGW}(f_{\rm LVK})$ by a factor of about three, since $(f_{\rm LVK}/f_*)^{0.026} \simeq 3$. This steep dependence of $h^2\Omega_{\rm IGW}(f_{\rm LVK})$ on $n_{\rm t}$ means that the upper limit on $n_{\rm t}$ is nearly independent of $r$, as seen in the bottom-left panel of figure~\ref{fig:r_nt_corner_bbn}. However, the steep dependence also means that $h^2\Omega_{\rm IGW}(f_{\rm LVK})$ is negligible for lower values of $n_{\rm t}$. As a result, the posterior closely follows the CMB-only posterior below the LVK upper limit on $n_{\rm t}$. The two probes are complementary: the CMB constrains the lower end of the allowed range of $n_{\rm t}$, while LVK constrains the upper end, as also noted in ref.~\cite{Lasky_2016}.

The CMB+LVK upper limit on $n_{\rm t}$ is slightly tighter than that of ref.~\cite{Galloni_2023}, $n_{\rm t} < 0.42$. Our constraint benefits from the latest LVK data \cite{LVK_2026}, which give a limit $\simeq 2.3$ times stronger than that from the third-observing-run data \cite{LVK_2021} used in ref.~\cite{Galloni_2023}. On the other hand, for the same $r$ and $n_{\rm t}$, ref.~\cite{Galloni_2023} predicts a larger present-day IGW spectral energy density than eq.~\eqref{eq:h2_omega_igw},\footnote{Ref.~\cite{Galloni_2023} uses the expression of refs.~\cite{Cabass_2016, Planck_2020_inflation}, which implicitly assumes $\Omega_\Lambda = 0$ \cite[sec.~21.3.7]{Maggiore_2018} and omits ${\cal G}(f)$.} which tightens their upper limit. These two effects act in opposite directions and partially cancel. Ref.~\cite{Lasky_2016} finds a weaker limit of $n_{\rm t} < 0.60$ at 95\% CL for $r(k_{\rm t} = 0.05\,{\rm Mpc}^{-1}) = 0.01$ using CMB data and data from the initial LIGO-Virgo run \cite{LV_2014}. The weaker limit on $n_{\rm t}$ is straightforwardly explained by noting that the current LVK upper limit on the stochastic GW background \cite{LVK_2026} is about three orders of magnitude lower than the initial limit in ref.~\cite{LV_2014}. The modest shift in $n_{\rm t}$ despite such a large improvement again illustrates how sensitive $h^2\Omega_{\rm IGW}(f_{\rm LVK})$ is to $n_{\rm t}$: the LVK upper limit on the stochastic GW background would need to improve by roughly eight orders of magnitude to begin testing models that satisfy the prior $r < -8n_{\rm t}$ (cf.\ the brown region and the orange arrow in figure~\ref{fig:h2_omega_gw_constraints}).

\paragraph{CMB+NANOGrav.}

If the entire NANOGrav signal is assumed to be of inflationary origin, the CMB+NANOGrav posterior strongly prefers a large positive tensor spectral tilt,
\begin{equation}
0.74 < n_{\rm t} < 0.97, \quad r < 0.036 \quad (95\%\ {\rm CL}).
\end{equation}
As shown by the brown region in figure~\ref{fig:h2_omega_gw_constraints}, primordial tensor power spectra that satisfy the prior $r < -8n_{\rm t}$ and are consistent with the CMB data predict an IGW spectral energy density at least six orders of magnitude below the NANOGrav measurement. A large positive tensor spectral tilt is needed to bridge this gap, as the red line in figure~\ref{fig:h2_omega_gw_constraints} illustrates: an $n_{\rm t} = 0.78$ spectrum satisfies both the CMB limit on $r$ and the NANOGrav measurement.

These results are consistent with previous studies of the NANOGrav data and the primordial tensor power spectrum. Ref.~\cite{Afzal_2023} fits the NANOGrav 15-year data and finds $n_{\rm t} \simeq -0.14\log_{10}r_{0.05}+0.58$, with $r_{0.05}$ defined at $k_{\rm t} = 0.05\,{\rm Mpc}^{-1}$ (while we define $r$ at $0.01\,{\rm Mpc}^{-1}$). After conversion to our pivot scale, this relation yields $n_{\rm t} \simeq 0.72$ at $r = 0.03$ and $n_{\rm t} \simeq 0.91$ at $r = 0.001$, close to our 95\% CL interval. Ref.~\cite{Galloni_2023}, using the NANOGrav 12.5-year data \cite{Arzoumanian_2020}, finds a lower and wider 95\% CL interval for the tensor spectral tilt, $0.47 < n_{\rm t} < 0.85$. The interval is lower for two reasons. First, ref.~\cite{Galloni_2023} uses a similar constraint on the GW spectral energy density, but at $f = 1\,{\rm yr}^{-1}$, about one decade above $f_{\rm NANO}$, so a smaller tensor spectral tilt is needed to match the NANOGrav signal. Second, as noted above for the CMB+LVK data, ref.~\cite{Galloni_2023} predicts a larger $h^2\Omega_{\rm IGW}$ for the same $r$ and $n_{\rm t}$, so again a smaller tensor spectral tilt is needed. The interval is wider because the NANOGrav data constrain the GW spectral energy density less well at $f = 1\,{\rm yr}^{-1}$ than at $f_{\rm NANO}$.

\paragraph{BBN.}

As discussed in section~\ref{subsec:bbn}, the total IGW energy density contributes to the relativistic energy density during BBN, which affects the predicted light-element abundances. Unlike the PTA and interferometer measurements of the GW spectral energy density at specific frequencies, the BBN constraint is a limit on the IGW energy density integrated over many decades of frequency.

We evaluate $\Delta N_{\rm eff}$ from eq.~\eqref{eq:bbn} on a grid in the $r$--$n_{\rm t}$ plane and exclude the points with $\Delta N_{\rm eff} \geq 0.151$ \cite{Yeh_2026}. The integral depends on its endpoints, most critically on the upper cutoff $f_{\rm end}$ for models with $n_{\rm t} > 0$. We do not vary the lower cutoff $f_{\rm BBN}$, as the BBN limits are weaker than the CMB constraints for $n_{\rm t} < 0$, where the lower cutoff matters. The 95\% CL BBN-allowed region for $f_{\rm end} = 10^8\,$Hz is shown in gray in figure~\ref{fig:r_nt_corner_bbn}. As can be seen in the figure, the BBN constraint is nearly a simple upper limit on $n_{\rm t}$ and depends on $r$ only very weakly. At $r = 0.032$ (the 95\% CL upper limit from CMB+LVK), the 95\% CL bound $\Delta N_{\rm eff} < 0.151$ requires
\begin{equation}
n_{\rm t} < 0.40\ (f_{\rm end} = 10^8\,{\rm Hz}), \quad n_{\rm t} < 0.48\ (f_{\rm end} = 10^4\,{\rm Hz}).
\end{equation}
The BBN limits on the tensor spectral tilt are similar to the LVK upper limit: nearly identical for $f_{\rm end} = 10^8\,$Hz and slightly weaker for $10^4\,$Hz.

These BBN limits are comparable to those of ref.~\cite{Calcagni_2021}, which uses the BBN bound $\Delta N_{\rm eff} < 0.41$ at 95\% CL \cite{Cyburt_2016} and evaluates the limits at $r = 0.068$, with $r$ defined at $k_{\rm t} = 0.05\,{\rm Mpc}^{-1}$. For upper cutoffs of $2.65 \times 10^8\,$Hz (grand-unification-scale inflation) and $2.30 \times 10^{13}\,$Hz (Planck scale), they find $n_{\rm t} < 0.42$ and $n_{\rm t} < 0.35$, respectively. As in our analysis, a higher cutoff gives a tighter limit on $n_{\rm t}$.

The BBN limits exclude the tensor spectral tilts required to explain the NANOGrav signal with IGWs, in line with ref.~\cite{Vagnozzi_2023}, which shows that an inflationary interpretation of the NANOGrav signal is compatible with BBN only for reheating temperatures $T_{\rm rh} \lesssim 10\,$GeV, corresponding to an upper cutoff of $\sim 10^{-7}\,$Hz \cite{Caprini_2018}. Such a low reheating temperature moves the upper cutoff of the BBN integral to just above the NANOGrav frequencies and thus reduces the total IGW energy density.

\subsection{Inflationary contribution to the NANOGrav signal}
\label{subsec:nanograv_fraction}

As noted above, the tensor spectral tilt required to explain the NANOGrav signal entirely with IGWs is inconsistent with the LVK and BBN limits. A single power-law primordial tensor spectrum cannot explain all of the observations, in agreement with previous studies \cite{Galloni_2023, Afzal_2023, Vagnozzi_2023}. Explaining the NANOGrav signal with IGWs would instead require a running \cite{Agazie_2025} or broken \cite{Benetti_2022} primordial tensor spectrum, or a low reheating temperature \cite{Afzal_2023, Vagnozzi_2023}.

A natural alternative is that most of the NANOGrav signal is due to a population of supermassive black hole binaries, with IGWs contributing only part of the observed signal. We can use our framework to quantify how much of the NANOGrav signal can be due to IGWs. To do this, we introduce an additional parameter, the fraction $p \in (0, 1]$ of the NANOGrav signal attributable to IGWs. This parameter enters eq.~\eqref{eq:nanograv} through the replacement $h^2\Omega_{\rm IGW} \rightarrow h^2\Omega_{\rm IGW}/p$. Because $p$ could span many orders of magnitude, we choose a log-uniform prior on $p$, $\log_{10}p \sim {\cal U}(-25, 0)$. With this prior on $p$, the NANOGrav data lose nearly all constraining power on $r$ and $n_{\rm t}$; the $r$ and $n_{\rm t}$ posteriors follow those from the other data, while the NANOGrav measurement informs $p$.

We focus on the combination of CMB+LVK+NANOGrav data, noting that we expect similar limits on $p$ from CMB+NANOGrav+BBN given the very similar upper limits on $n_{\rm t}$ from LVK and BBN. With both $r$ and $n_{\rm t}$ free, we find that only a tiny fraction of the NANOGrav signal can be due to IGWs: $p < 0.021\%$ at 95\% CL. If we instead impose the prior $r < -8n_{\rm t}$ of eq.~\eqref{eq:violation_rnt}, the IGW fraction of the NANOGrav signal becomes negligible, $p < 1.3 \times 10^{-5}\%$ at 95\% CL. Within the power-law model, the observed NANOGrav signal must therefore be nearly entirely of non-inflationary origin, most plausibly astrophysical.

\subsection{Comparison with inflationary models}

The upper limit on $r$ constrains the energy scale of inflation, while the limits on the tensor spectral tilt test the shape of the primordial tensor power spectrum. Two thresholds are of particular interest: excluding $n_{\rm t} > 0$, a result that would agree with the slow-roll prediction, and excluding $n_{\rm t} < 0$, a result that would contradict it. The current constraints are closer to excluding $n_{\rm t} > 0$: the CMB+LVK upper limit, $n_{\rm t} < 0.39$, is closer to zero than the lower limit, $n_{\rm t} > -1.24$ (both at 95\% CL). The 95\% CL BBN upper limit is similar, $n_{\rm t} < 0.40$--$0.48$, depending on $f_{\rm end}$. These limits still allow both positive and negative $n_{\rm t}$, so current data are not yet able to test the slow-roll prediction $n_{\rm t} = -r/8$ or to distinguish between models that satisfy or violate the consistency relation.

As shown in section~\ref{subsec:nanograv_fraction}, inflationary models with a power-law primordial tensor spectrum cannot account for an appreciable part of the NANOGrav signal. Models that break the power law, such as axion inflation, can instead produce an enhanced signal at frequencies probed by PTAs and interferometers \cite{Garcia-Bellido_2024, Barbon_2026}, with a shape that depends strongly on the form of the potential. These predictions rely on approximations whose validity is still under study \cite{Figueroa_2023, Figueroa_2025}. Examples of the IGW spectral energy densities generated in axion inflation can be found in figures~2--6 of ref.~\cite{Barbon_2026}.

Our analysis cannot directly probe the form of the axion potential, since axion inflation produces strong deviations from the power-law form of eq.~\eqref{eq:tensor_spectrum}. Our parameterization also does not capture the chirality of the IGWs produced in axion inflation \cite{Cook_2012}.

\section{Conclusions}
\label{sec:conclusions}

We have presented new constraints on the tensor-to-scalar ratio $r$ and the tensor spectral tilt $n_{\rm t}$ of IGWs from the combination of the latest CMB data from \planck, ACT, BICEP/Keck, SPT-3G, and SPTpol with GW observations from NANOGrav and LVK, and with the BBN bound on the total IGW energy density. Together, the CMB, GW, and BBN data span at least 23 decades in frequency, providing a long lever arm for constraining the tensor spectral tilt.

Using CMB data alone, we find $-1.1 < n_{\rm t} < 1.5$ and $r < 0.033$ at 95\% CL, the tightest CMB-only constraint on the tensor spectral tilt to date. The upper limit on $r$ is slightly tighter than in the BK18 analysis \cite{BK_2021} because we allow $n_{\rm t} \neq 0$. Compared with a previous analysis based on \planck and BICEP/Keck data \cite{Galloni_2023}, the upper limit on $n_{\rm t}$ improves by more than a factor of two owing to the small-scale ACT and SPT data. Adding the LVK upper limit reduces the allowed range to $-1.24 < n_{\rm t} < 0.39$, with $r < 0.032$, tighter than the previous CMB+LVK constraint \cite{Galloni_2023}. The two probes are complementary: the CMB constrains negative tensor spectral tilts, while LVK, which probes frequencies about 18 decades above the pivot frequency, constrains positive ones.

The BBN bound provides a second independent upper limit on $n_{\rm t}$. At $r = 0.032$ (the 95\% CL upper limit from CMB+LVK), the 95\% CL BBN bound requires $n_{\rm t} < 0.40$ and $n_{\rm t} < 0.48$ for upper cutoffs of $10^8$ and $10^4\,$Hz, respectively. The BBN limits are comparable to the LVK upper limit, with the $f_{\rm end} = 10^8\,$Hz limit nearly identical to it.

If the entire NANOGrav signal is attributed to IGWs, the CMB+NANOGrav posterior requires a large positive tensor spectral tilt, $0.74 < n_{\rm t} < 0.97$ (95\% CL), which is excluded by both the LVK and BBN limits. A single power-law primordial tensor spectrum therefore cannot explain the NANOGrav signal together with the other datasets. Allowing only a fraction of the signal to be of inflationary origin and combining the CMB, LVK, and NANOGrav data, we find that IGWs contribute less than 0.021\% (95\% CL) of the NANOGrav signal. Thus, the NANOGrav signal must be nearly entirely of non-inflationary origin, most plausibly from supermassive black hole binaries \cite{Agazie_2023_SMBHB, Antoniadis_2024}. An inflationary explanation for the NANOGrav signal would require departures from a single power law, such as a running \cite{Agazie_2025} or broken \cite{Benetti_2022} primordial tensor spectrum, or a low reheating temperature \cite{Afzal_2023, Vagnozzi_2023}.

Despite the improved constraints, current data still allow both positive and negative $n_{\rm t}$, and therefore cannot yet test the $n_{\rm t} = -r/8$ prediction of the simplest single-field slow-roll models or distinguish these models from those that violate the consistency relation. While many inflationary models predict a power law with a constant tensor spectral tilt, in some dissipative inflation models the IGW spectral energy density is strongly enhanced at frequencies probed by PTAs or interferometers \cite[e.g.,][]{Garcia-Bellido_2024, Barbon_2026}. A detailed comparison with the predicted IGW spectral energy densities is beyond the scope of this work and would require further progress on both the observational and theoretical fronts. First, a more detailed description of the NANOGrav signal and a more refined characterization of the LVK upper limit are needed, since the predicted spectral features fall within the frequency bands of these probes. Second, more reliable predictions of the IGW spectral energy density require a better understanding of the role of spatial inhomogeneities of the inflaton \cite{Figueroa_2023, Figueroa_2025}. As this work shows, combining multiple probes across a wide range of frequencies will be crucial for a detailed understanding of the primordial tensor power spectrum.

Future observations will improve the constraints on $r$ and $n_{\rm t}$ across the frequency range. Next-generation CMB experiments such as the South Pole Observatory (including SPT-3G+) \cite{Natoli_2026}, the Simons Observatory \cite{Ade_2019}, and LiteBIRD \cite{LiteBIRD_2023} will tighten the upper limit on $r$ by an order of magnitude or more. A detection of $r$ would fix the amplitude of the primordial tensor power spectrum at the pivot frequency, so that the CMB and the high-frequency limits would constrain $n_{\rm t}$ directly rather than in combination with $r$. At high frequencies, further LVK observing runs, as well as next-generation ground-based interferometers such as the Einstein Telescope \cite{Abac_2026} and Cosmic Explorer \cite{Evans_2023}, will continue to improve the detection sensitivity for the stochastic GW background. The planned space-based Laser Interferometer Space Antenna (LISA) \cite{Auclair_2023} will additionally probe the stochastic GW background at millihertz frequencies, filling the gap between the PTA and ground-based interferometer bands. Together, these experiments will enable significantly better tests of the shape of the primordial tensor power spectrum across many decades of frequency.

\begin{acknowledgments}
The Melbourne authors acknowledge support from the Australian Research Council's Discovery Project scheme (No.~DP260100705). SAS and JZ are supported by the Kavli Institute for Cosmological Physics. This research was supported by The University of Melbourne's Research Computing Services and the Petascale Campus. SAS thanks Juan Garc\'ia-Bellido for his hospitality during a visit to the Instituto de F\'isica Te\'orica, and Lorenzo Sorbo for helpful discussions on axion inflation.

The authors used Claude (Anthropic) to assist with language editing and reviewing parts of the analysis code. All scientific content and conclusions are the authors' own, and the authors take full responsibility for the final text.
\end{acknowledgments}

\bibliographystyle{jsty3-author}
\bibliography{refs}

\end{document}